# API-driven Physical Prototypes

Matching the Accessibility of Virtual Prototyping

Axel Sauer, Robert Bosch GmbH, Renningen, Germany (*axel.sauer@de.bosch.com*)

Tim Kraus, Robert Bosch GmbH, Renningen, Germany (*tim.kraus@de.bosch.com*)

Ingo Feldner, Robert Bosch GmbH, Renningen, Germany (*ingo.feldner@de.bosch.com*)

***Abstract*—Virtual prototyping has become a cornerstone of modern HW/SW co-design, enabling early software development and system evaluation without relying on physical hardware. However, virtual prototypes reach their limits in scenarios where no cycle-accurate model is available, simulation time would be prohibitively long or the complete system context – including peripherals, memories and real-world I/O – cannot be adequately modeled. In such cases, physical prototypes (PPs) remain indispensable for accurate performance analysis. Yet, accessing and integrating physical prototypes into development workflows is often cumbersome, lacking the simplicity, reproducibility and scalability that engineers have come to expect from virtual prototyping environments. This work presents an API-driven approach that makes access to physical prototypes as seamless as working with virtual ones. By abstracting hardware access behind a uniform, strongly typed interface, we enable consistent integration, reproducible test execution and scalable deployment of physical prototype setups. The proposed solution integrates seamlessly into the established SUNRISE framework, allowing development teams to transparently switch between virtual and physical targets without changing their tooling or workflows. We demonstrate how this approach closes the gap between virtual and physical prototyping and lowers the barrier to incorporating physical hardware into automated evaluation pipelines.**

## I. Introduction

The growing complexity of embedded systems and the increasing demand for efficient hardware/software co-design workflows have motivated the development of the SUNRISE framework – a cloud-enabled virtual prototyping infrastructure that abstracts simulation technologies behind standardized APIs. In this work, we extend the SUNRISE framework with support for so-called *physical prototypes (PPs)*, driven by demand from the community. Unlike purely virtual simulation environments, physical prototypes represent any kind of real-hardware execution target, including evaluation boards equipped with a System-on-Chip (SoC), emulators, FPGA-based platforms or dedicated prototyping solutions.

A key challenge when integrating physical hardware into a managed infrastructure is ensuring secure, seamless connectivity without exposing hardware targets to external attack surfaces. This paper presents a novel concept for integrating physical prototypes into cloud-managed workflows while maintaining security and accessibility.

## II. Related Work

The SUNRISE framework has been presented and refined in prior work [1][2][3], building a foundation for API-driven virtual prototyping across flexible compute back-ends.

The concept of integrating remote compute clients into managed software infrastructures is well established across several domains and shares fundamental principles with the approach presented in this work.

Continuous integration and delivery (CI/CD) platforms, most notably GitHub Actions, support the notion of *self-hosted runners* – agent processes that register themselves with a central orchestration service by initiating an outbound connection [4]. However, CI/CD runners are tightly coupled to a single platform and its proprietary API and their execution model targets software build pipelines rather than hardware performance evaluation. There is no notion of standardized, open interfaces for hardware execution targets or structured collection of digital hardware performance metrics.

In the IoT domain, resource-constrained devices communicate with cloud brokers using outbound-only protocols such as MQTT [5], explicitly decoupling devices from assumptions about network topology. However, these protocols are optimized for small telemetry messages and are unsuitable for transferring large binary artifacts such as firmware images or multi-gigabyte trace files required in hardware evaluation workflows. Eclipse Hono [6] extends this model with a structured, client-initiated connectivity framework in which devices register with and poll a cloud-hosted broker.

A common limitation across these approaches is that each client is permanently bound to exactly one server: the system topology is fixed and centrally managed, with no mechanism for a client to interact with multiple orchestration instances. The PP concept introduced in this work removes this constraint: a PP can interact with multiple SUNRISE instances, enabling a flexible *multi-server topology*.

## III. The SUNRISE Framework

The SUNRISE framework, available as open-source software [7], simplifies access to simulation technologies through standardized abstractions independent of the underlying compute infrastructure. It structures execution as a generic workflow (configure, build, run, analyze) and separates three roles: simulation user, system integrator and infrastructure operator.

As shown in Figure 1, the *Runtime Manager* is the central engine connecting user front-ends via the *Evaluation API (EvalAPI)* to compute back-ends. Simulation platforms are bundled as self-contained *Systems* and executed inside containers for reproducibility. Initially, SUNRISE supported only virtual prototypes (VPs) integrated via the *System API (SysAPI)*. This work extends the framework on the back-end side to PPs through a dedicated *Physical Prototype API (PPAPI)*, following the same structural principles as the SysAPI while addressing the specific requirements of real hardware targets.

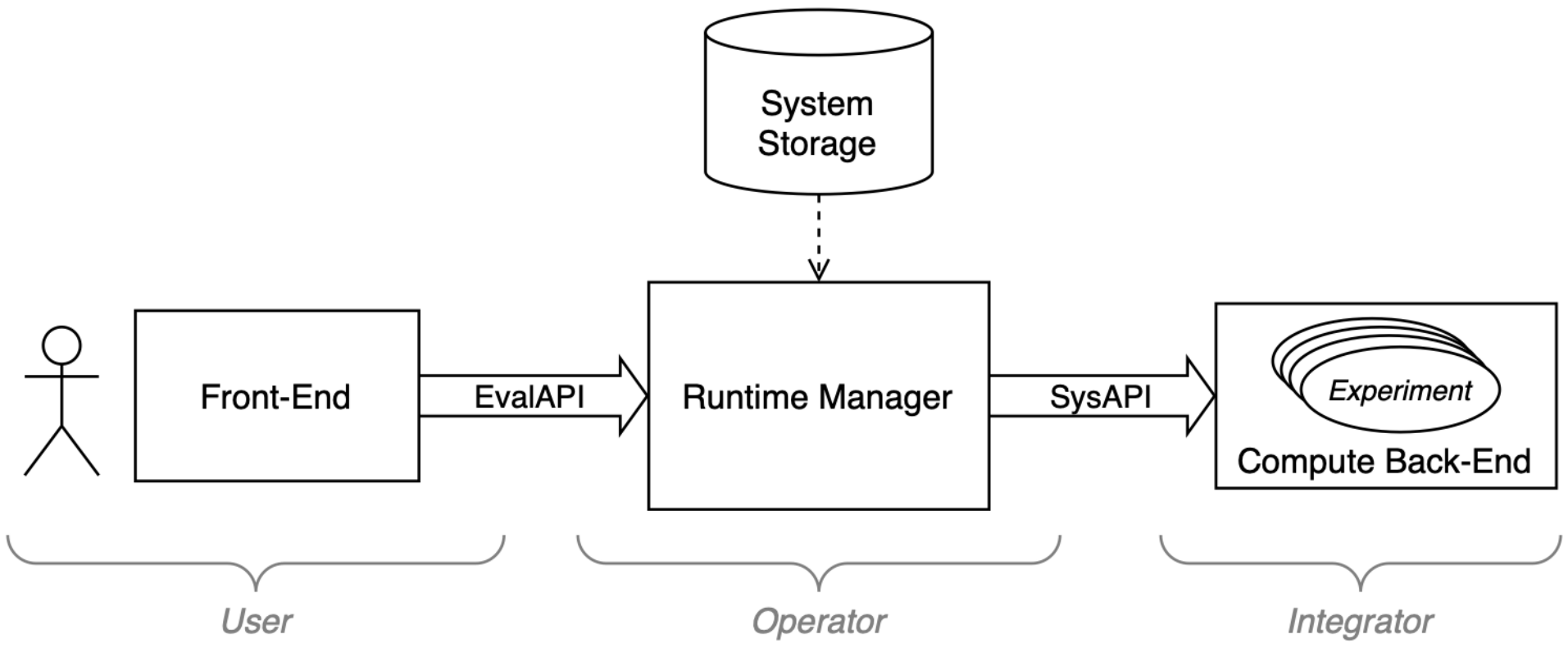

Figure 1: SUNRISE framework overview

## IV. Physical Prototype Concept

Virtual prototypes provide a controlled and reproducible execution environment, but their applicability depends on model availability and accuracy. Cycle-accurate models and RTL-level simulations are often unavailable, incomplete, impractically slow or prohibitively expensive to develop and maintain. While approximate models may suffice for certain use cases, scenarios involving external stimuli, real-world I/O timing or interaction with physical peripherals remain difficult to replicate accurately in simulation. Physical prototypes thus remain indispensable for reliable performance analysis and system validation in such contexts. This work extends the SUNRISE framework to support physical execution targets, including SoC evaluation boards, FPGA-based platforms and hardware emulators.

## *A. API-Driven Hardware Access*

The central design principle is to abstract hardware access behind the same standardized interface already used for virtual prototypes. From the front-end perspective, a PP behaves like any other registered system: it can be selected as an execution back-end, parameterized through the standard experiment workflow and its results are retrieved through the same result-object mechanism. This uniform interface allows workflows to operate transparently across virtual and physical targets without modification.

On the PP side, a lightweight *Physical Prototype Gateway (PPG)* application is deployed on a host system attached to the hardware target. The gateway is responsible for registering the PP with a SUNRISE Runtime Manager, executing experiment steps by invoking the SysAPI locally and reporting results back through the established experiment data flow. Figure 2 shows an overview of PP integrations into the SUNRISE framework.

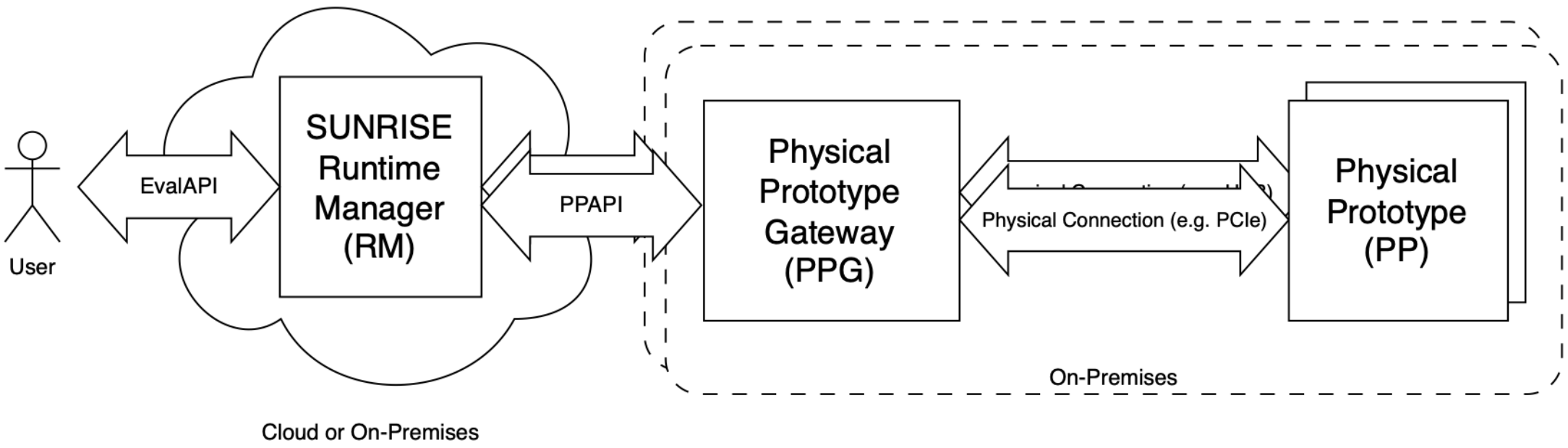

Figure 2: SUNRISE framework – Physical Prototypes overview

## *B. Reversed Communication Flow*

A key challenge in integrating physical hardware into a managed infrastructure is network security. Conventional implementations require hardware targets to expose inbound ports reachable from the Runtime Manager – a configuration typically prohibited in secured networks.

The proposed architecture employs a *reversed communication flow*, illustrated in Figure 3. PPGs act as clients that autonomously initiate an outbound connection to the Runtime Manager, register their capabilities and maintain a persistent session for receiving and acknowledging experiment jobs. The Runtime Manager never directly contacts the PP; instead, it responds to inbound registrations and queues jobs for PPGs to poll. This client-initiated model eliminates the need to expose inbound ports on the hardware side, substantially reducing the network attack surface.

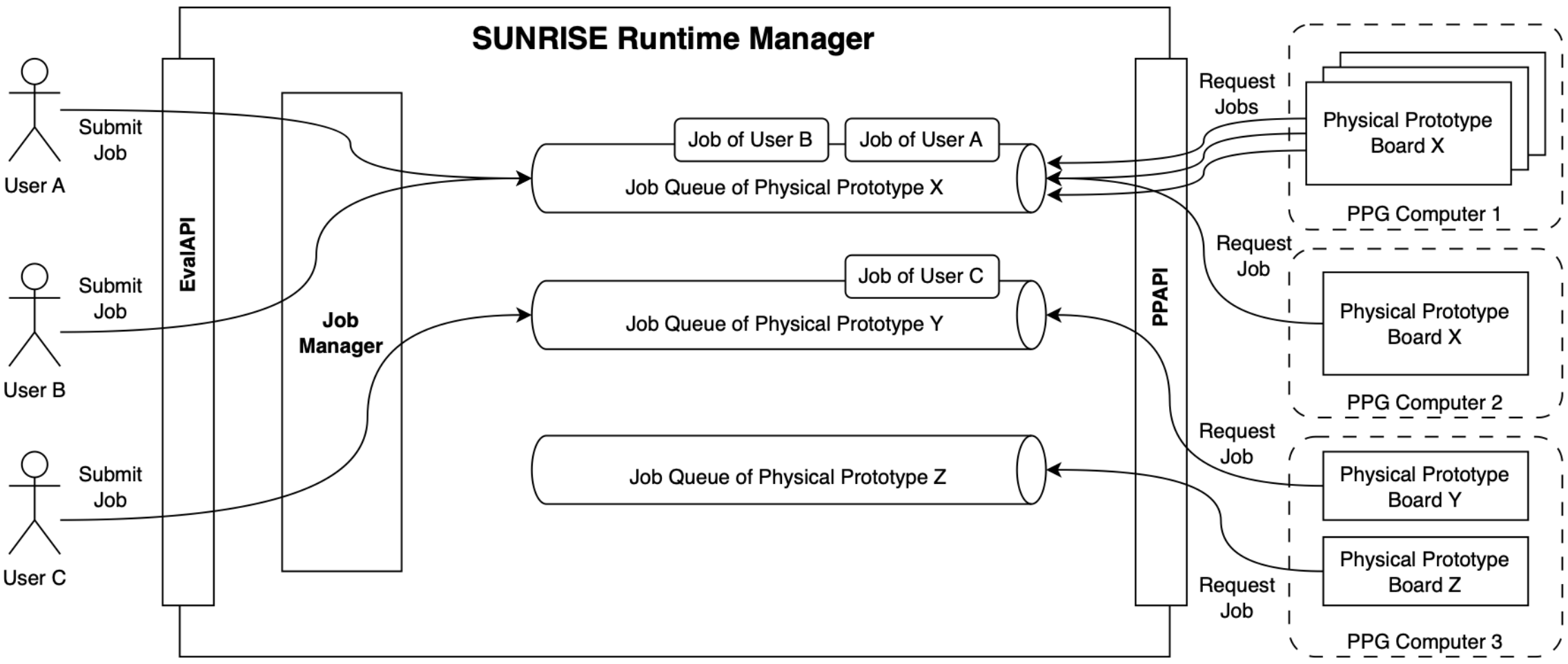

Figure 3: Queue-based communication concept for Physical Prototypes

Figure 4 shows the resulting API interaction sequence. The PPG first signals presence via periodic heartbeats, which continue throughout job polling and execution to maintain the active registration. Concurrently, the PPG retrieves pending jobs through long-polling requests. Each job contains a list of input files that the PPG must download prior to execution. Once all files are retrieved, the PPG triggers execution on the physical target and uploads all generated artifacts before sending a final acknowledgment.

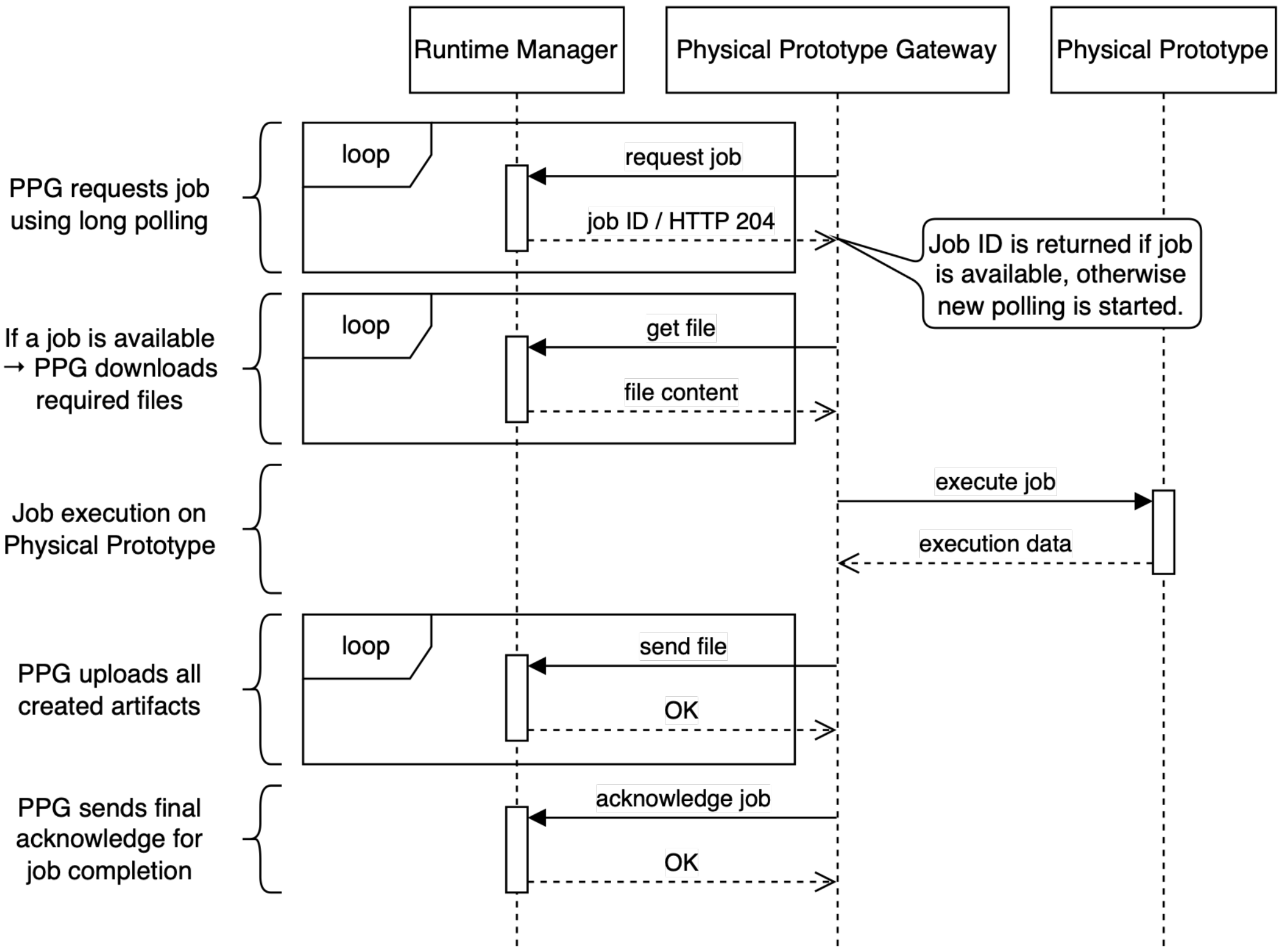

Figure 4: Physical Prototype API interaction sequence

Table 1 lists all endpoints of the PPAPI, covering status updates, job polling, file transfer and acknowledgments. The endpoint design is inspired by the Eclipse Hono HTTP adapter specification [8]. This alignment is intentional: SUNRISE PPs and Eclipse Hono IoT devices share a common operational model – both are remotely managed endpoints that require secure, inbound-firewall-friendly connectivity. Adopting a compatible API structure positions the PPAPI to benefit from future extensions covering device management, user management and additional security features already available in the Eclipse Hono ecosystem.

Table 1: PPAPI REST endpoints

| Endpoint | Method | Description |
| --- | --- | --- |
| /telemetry/{identifier} | POST | Updates the last-seen heartbeat for a physical prototype. |
| /commands/{identifier} | GET | Long-polls for the next job; returns HTTP 204 if none is available. |
| /download/{job id}/{filepath} | GET | Downloads an input file prepared for the job. |
| /upload/{job id}/{filepath} | POST | Uploads a result file as raw binary data. |
| /ack/{job id} | POST | Acknowledges job completion or reports an error with message. |

### *C. Multi-Server and Self-Organized Operation*

Unlike CI/CD self-hosted runners, which are bound to a single platform instance [4], the PPG supports a *multi-server topology*. A single PP can register with multiple SUNRISE Runtime Manager instances simultaneously, enabling hardware sharing across organizational boundaries without reconfiguration. PPGs operate in a self-organized manner: they announce their target system and withdraw gracefully when the hardware is unavailable, allowing PPs to be pooled and dynamically assigned to workloads.

The PPAPI itself introduces no inherent scalability constraint: as a standard REST interface, it is a proven standard in large-scale internet infrastructures. Within a single host machine, scalability is bounded by the physical interface used to attach target hardware. For USB-connected boards, practical operating limits are reached at approximately 20–32 simultaneously active devices per host controller, depending on bandwidth consumption and interrupt endpoint usage [9]. Other interfaces impose stricter constraints: PCIe, for example, limits the number of addressable endpoints by bus topology and controller slot count. Scaling beyond these per-host boundaries is achieved by distributing the hardware pool across multiple PPG host machines, each independently registering with the Runtime Manager and contributing its locally attached boards.

## V. EXAMPLE: STM32 NUCLEO BOARD INTEGRATION

To demonstrate physical prototype integration, we integrated a set of STM32 Nucleo evaluation boards [10] as physical targets within the SUNRISE framework. Nucleo boards, equipped with STM32 microcontroller units (MCUs), are widely used in embedded systems development and represent a typical real-hardware integration scenario. The adaptation involved three steps, as illustrated in Figure 5:

- **Hardware Setup:** Each Nucleo board was connected via USB to a workstation computer, providing power and a communication interface through the on-board ST-LINK debugger. The ST-LINK exposes two logical channels: a programming interface for flashing the MCU and a virtual serial port (VCP) for UART communication between the host and the MCU. The host is a corporate-managed device residing inside a protected network.

- **PPAPI Implementation:** A Python-based PPAPI template wrapper implements the full communication protocol and control logic, so integrators focus exclusively on board-specific adaptation without requiring knowledge of PPAPI internals. The first board required approximately two days to integrate, covering the initial headless setup. Subsequent variants were integrated in under one day each, as the core implementation was reusable with minimal modifications. The well-defined SUNRISE APIs and data formats further reduced integration effort by providing a clear, predictable structure that facilitates automated code generation.

- **Deployment:** Although the PPG can be deployed directly on the host machine, we chose to package it as a Docker container bundling the PPAPI client implementation and board drivers, as this improves maintainability and portability while keeping the host isolated from direct hardware access. This approach enables scalable deployment of multiple PPGs on a single host by mounting each board's USB device into the respective container.

Two distinct artefact exchanges take place during execution: The Runtime Manager communicates with the PPG via the PPAPI protocol, supplying the firmware binary for flashing. The PPG then programs the MCU via the ST-LINK and collects the results, which comprise a structured performance metric object (JSON), the full UART log captured over the VCP and board execution details including the firmware execution log.

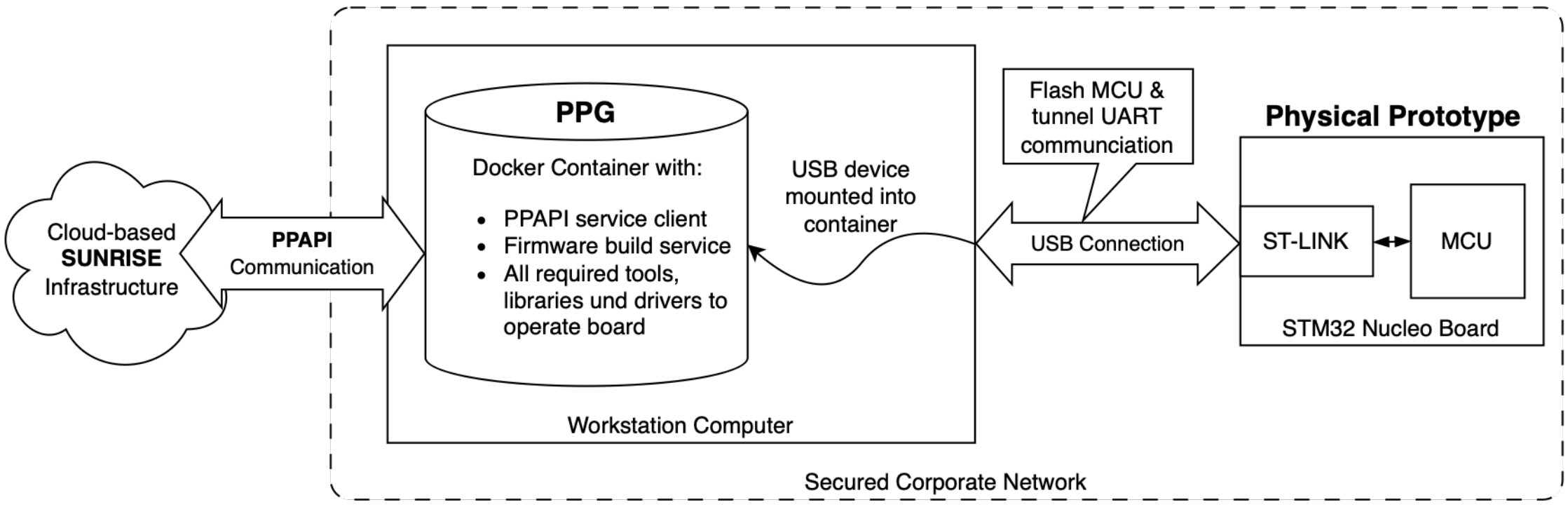

Figure 5: Overview of the STM32 Nucleo board integration using the Physical Prototype API

## VI. Case Study: Embench IoT Benchmark Suite

As a case study, the Embench IoT benchmark suite [11] was executed on several STM32 Nucleo evaluation boards as physical targets. This class of benchmarks demands a fully cycle-accurate system to yield reliable performance results, making PPs a particularly well-suited execution platform for this use case. The suite comprises multiple individual benchmarks, each compiled and executed as a standalone firmware image on the target MCU. As each benchmark runs independently, SUNRISE’s PP scheduling can distribute them across a board pool in parallel, reducing total suite run time with increasing board count up to the limit imposed by fixed per-experiment overhead. The evaluation covers both the workflow for bringing the benchmark suite onto the physical boards and the resulting execution time characteristics.

### *A. Virtual-to-Physical Prototype Transition*

The Embench IoT bring-up was initially performed using Renode-based virtual prototypes [12], which are integrated as systems into SUNRISE and therefore share the exact same EvalAPI – without any modifications – as used for the physical prototypes. The Renode models cover the same STM32 Nucleo boards available in the Renode board database [13], making it straightforward to maintain a consistent system representation as both a VP in Renode and a PP on real evaluation hardware. Because Renode functionally simulates both the target MCU's instruction set and its peripherals, the same compiled firmware binary executes unchanged on both the virtual prototype in Renode and the physical Nucleo board. However, cycle count measurements across the Embench IoT suite revealed that the virtual prototypes reported on average 85.6% fewer cycles than the physical targets, as Renode is intentionally not designed for cycle-accurate performance measurement.

All Embench benchmarks were subsequently deployed and executed via the PPAPI on the physical boards. The abstraction provided by the EvalAPI enabled fast and reproducible runs across multiple configurations – including different compiler optimization flags and memory mapping variants – without any changes to the front-end workflow. This confirmed that the same experiment parameterization and result collection mechanisms used for virtual prototypes apply transparently to physical targets.

The reversed communication flow was validated in environments with strict outbound-only firewall policies: PPGs established connections to the Runtime Manager without requiring any inbound firewall rules. Compared to conventional access via vendor-specific toolchains or manual SSH sessions, the SUNRISE PP integration provides a standardized and automatable workflow that matches the accessibility of virtual prototyping.

### *B. Execution Time Analysis*

Figure 6 shows the total board execution time for the complete Embench IoT suite on the STM32 Nucleo F412ZG as a function of the number of parallel boards. All experiments were conducted on a host machine equipped with an Intel Core i5-12600K CPU (10 cores). The execution phase encompasses board initialization – including firmware flashing and the boot sequence – as well as the benchmark code execution itself, with PPAPI protocol overhead remaining negligible throughout.

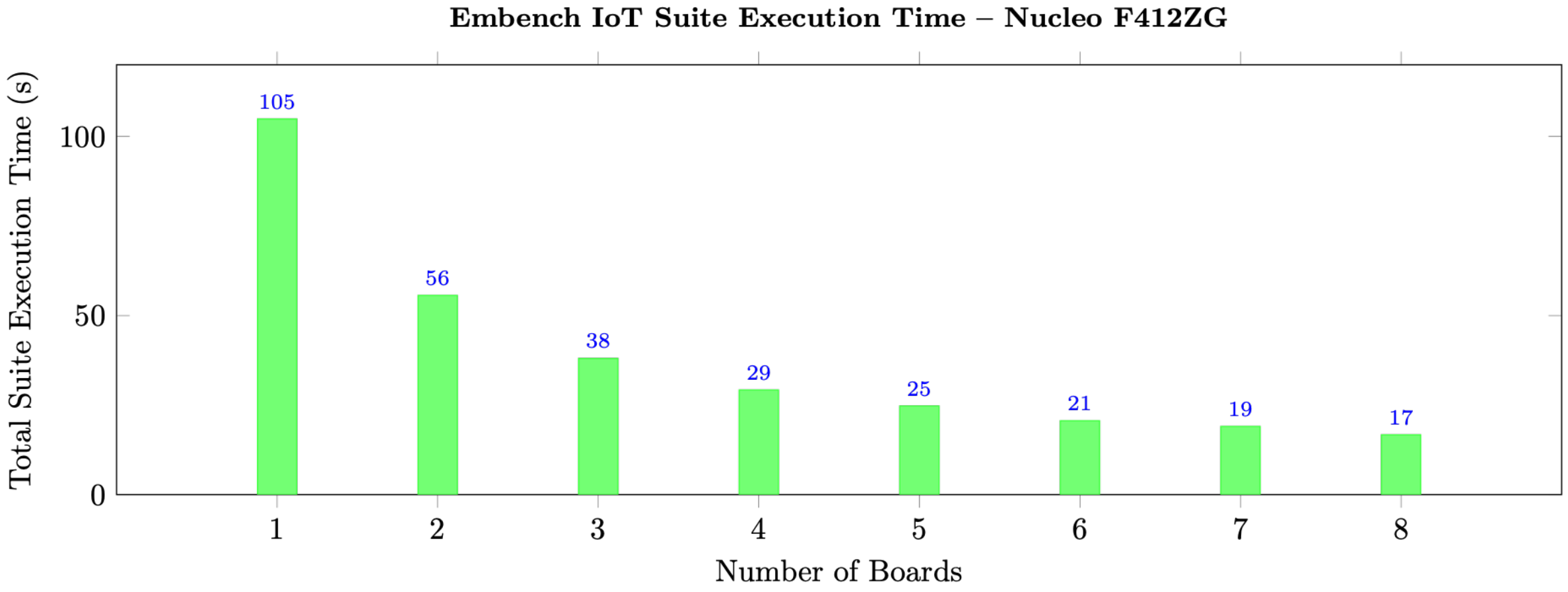

Figure 6: Total board execution time for the Embench IoT suite on the STM32 Nucleo F412ZG

Since each Embench benchmark is an independent firmware executed in isolation, the SUNRISE Runtime Manager schedules individual benchmark runs across all available boards in parallel. The measured execution times follow Amdahl's law closely. The non-parallelizable overhead corresponds to a serial fraction of 4.2% of the single-board runtime. The remaining 95.8% of execution time is parallelizable, producing a speedup that closely tracks the theoretical $1/n$ curve for the board counts evaluated. For reference, the Renode-based virtual prototypes completed the full suite in 50.3s (sequential) and 6.8s (parallel) of host wall-clock time – note that this measures simulation throughput on the host machine, not the simulated MCU execution time.

## VII. CONCLUSION

In this paper, we demonstrated that API-driven integration of PPs into the SUNRISE framework makes access to physical hardware targets as simple and reproducible as working with virtual prototypes. By abstracting hardware access behind the standardized EvalAPI interface already established in the framework, workflows operate transparently across virtual and physical execution targets without modification. This uniform interface enables seamless transitions between model types across the development cycle: teams can begin with VPs, which are typically available earlier for new hardware platforms and switch to PPs as physical hardware becomes accessible.

The reversed communication flow adopted by the PPG eliminates the need to expose inbound network ports on the hardware side, enabling secure integration into corporate network environments. The multi-server registration model further allows PP resources to be shared and dynamically allocated across organizational boundaries, enabling deployment across distributed environments such as labs or compute centers. Furthermore, the REST-based PPAPI inherently enables remote access, allowing developers to interact with PPs from any location without being physically present at the hardware.

Results confirm that the integration effort for a new physical target is comparable to that of a new virtual prototype in SUNRISE, with reproducible, parameterized experiment workflows executing on physical hardware using the same automation infrastructure as simulation. Thus, the benefits of the well-established, simulation-based SUNRISE workflows carry over directly to physical targets. As demonstrated by the Embench IoT case study on STM32 Nucleo evaluation boards, the same compiled firmware binaries executed on both Renode-based virtual prototypes and physical boards, with all front-end workflows remaining unchanged. Parallel scheduling across a board pool reduced total benchmark suite run time in accordance with Amdahl's law, with 95.8% of the workload being parallelizable and a measured serial fraction of only 4.2%, making the PP approach well suited for larger board farms and unlocking use cases that are impractical with conventional single-board access – in particular, systematic Design Space Exploration (DSE) across combinations of software configurations and hardware variants, as well as AI workload deployment optimizations.

Together, these results confirm that the PP approach closes the gap between virtual and physical prototyping, lowering the barrier to incorporating real hardware into automated workflows.

Future work will pursue two directions. First, we plan to extend the framework towards FPGA-as-a-Service (FaaS) scenarios [14], [15]. Second, we will develop a more secure PP registration concept that covers authentication and fine-grained access control.

## Acknowledgments

This work is partially funded by the European Union’s HORIZON Chips JU grant agreement No. 101194371 (RIGOLETTO).